\documentclass{article}

\usepackage{arxiv}

\usepackage[utf8]{inputenc} 
\usepackage[T1]{fontenc}    
\usepackage{hyperref}       
\usepackage{url}            
\usepackage{booktabs}       
\usepackage{amsfonts}       
\usepackage{nicefrac}       
\usepackage{microtype}      
\usepackage{lipsum}
\usepackage{color}
\usepackage{algorithm}
\usepackage{algorithmic}
\usepackage{amsmath,amsfonts,amssymb}
\usepackage{subfigure}
\usepackage{lineno}
\usepackage{graphicx}
\usepackage{bm}
\graphicspath{{Figures/}}
\usepackage{subfigure}

\title{Evolutional machine learning-based\\
global field reconstruction of transient flows}

\author{
Kodai Nagano$^{[1]}$,
Ryo Koshikawa$^{[1]}$,
Yifan Du$^{[2]}$,
Kai Fukami$^{[1,*]}$\\
~\\
$[1]$ Department of Aerospace Engineering, Graduate School of Engineering, Tohoku University, Sendai, 980-8579, Japan\\
$[2]$ Department of Naval Architecture and Marine Engineering, University of Michigan, Ann Arbor, MI 48109, USA\\
~\\
Corresponding author: kfukami1@tohoku.ac.jp
}

\begin{document}
\maketitle

\begin{abstract}
Reconstructing global flow fields from sensor readings with machine learning is generally accurate within the training data.
However, their performance degrades toward data regimes in which the model representations are not adopted for physically extrapolatory scenarios.
This becomes a particular issue for unsteady flows with a time-varying base state.
This study proposes an evolutional machine-learning-based flow field reconstruction from sensors, which updates the basis or weight distribution inside the model based on transient flow dynamics measured by sensor readings.
We consider extreme vortex-gust-aerofoil interactions in two and three dimensions which exhibit sharp and drastic excitation of aerodynamic responses within a short time duration, necessitating the current evolving reconstruction approach.
Complex, transient flow patterns after the vortex gust encounter can be reconstructed by accordingly evolving the current model even if the model is trained with the early stage of extreme vortex-aerofoil interactions.
This indicates that the transient flow dynamics in an ambient space can be described by lower-dimensional variables and appropriate time-varying modes. 
The present technique with the concept of evolutional bases can support a range of data-driven field reconstruction and reduced-order modeling in fluid mechanics.
\end{abstract}

\section{Introduction}\label{sec:intro}

Reconstructing spatially resolved flow fields from limited measurements is often required for analysing unsteady flows.
However, it is particularly challenging to recover spatio-temporal behaviours of flows with unsteady base states~\cite{linot2025extracting}.
When reconstruction relies on a model trained on data curated from an early stage of the transient trajectory, the states in which new flow structures form and interact over time are often absent from the training data, causing severe extrapolation for the model~\cite{fukami2026guide}.
This paper argues that it is possible to robustly gain situational awareness of transient fluid flows from limited measurements even outside the training regime. 
This is achieved with the concept of evolutional bases, which provides sensor-informed transient flow dynamics to the weights of the machine-learning model.

A variety of approaches have been developed for flow field reconstruction.
Linear techniques are used to express the field as a combination of modes and estimated coefficients from sensor readings \cite{callaham2019robust,manohar2018,nair2020leveraging,fukami2020assessment}.
Nonlinear machine-learning techniques have also been increasingly examined~\cite{brunton2020,vinuesa2022,taira2025ml,fukami2026guide}.
They can often reduce the number of required sensors owing to the incorporated nonlinearities into the models \cite{fukami2019super,fukami2023super}.
Such nonlinear machine-learning approaches have also been extended to generalise across flow conditions \cite{wu2025} and to quantify the uncertainty of reconstruction \cite{maulik2020probabilistic,mousavi2025}.
The knowledge of the governing equations and flow dynamics can be incorporated into the model formulation to improve the physical validity of flow reconstruction \cite{raissi2019physics,page2025}.

Modern nonlinear models are well-designed to reconstruct a flow by interpolating among the flow states contained in the training data \cite{fukami2024data,taira2025ml}.
For statistically steady flows, including periodic wake shedding and wall-bounded turbulence without time-varying forcing, such interpolatory models may be sufficient for accurate reconstruction as statistically similar coherent structures repeatedly appear over time.
The future states can then be regarded as seen data during the training process \cite{discetti2023machine,fukami2026guide}.
For transient flows, in contrast, structures that have not existed before can appear as the flow develops, resulting in the reconstruction being extrapolation.
In other words, some special care may be needed for robust transient flow reconstruction.

To address this extrapolation problem, we consider varying the mode or weight distribution of the model, along with a mathematical analogy between linear and nonlinear data-driven flow reconstructions.
Given linear modes $\bm{\Phi}$ and coefficient representation $\bm{a}(\bm{s}(t), t)$ for sensor readings $\bm{s}(t)$, a linearly reconstructed field $\bm{q}(t)$ is often expressed as $\bm{q}(t) \approx \bm{\Phi}\bm{a}(\bm{s}(t), t)$ \cite{callaham2019robust}.
One can argue that modes obtained from an earlier stage of transient flows cannot accurately reconstruct a later stage, as the modes $\bm{\Phi}$ do not include information about extrapolation in time.

To follow newly emerging structures over time, linear time-dependent modes have been developed, in which the modes themselves vary in time together with the flow.
Time-dependent modes can be derived with the linearised governing equations \cite{babaee2016minimization} or stored flow field data \cite{zamani2022scalable,zamani2026data}.
Such time-varying modes enable the robust representation of transient flows in the form $\bm{q}(t) \approx \bm{\Phi}(t)\bm{a}(t)$, with the time-varying modes $\bm{\Phi}(t)$.
This idea has been used for reduced-order modeling~\cite{zamani2026data} and sparse reconstruction in fluid mechanics~\cite{donello2023oblique}.

Based on the analogy between linear reconstruction $\bm{q} = \bm{\Phi}\bm{a}(\bm{s})$ and nonlinear reconstruction $\bm{q} = \mathcal{F}(\bm{s}; \bm{W})$, we now consider incorporating the idea of time-evolving bases into nonlinear machine-learning-based flow field reconstruction.
As such, the parameter or weight distribution $\bm{W}$ inside the nonlinear machine-learning model is no longer stationary over time, while it is fixed in a standard setting.
Note that this analogy between the linear modes and the weights inside machine-learning models has often been used to analyse nonlinear modes extracted through autoencoders \cite{murata2020nonlinear,fukami2020hierarchical,eivazi2022towards,fukagata2025compressing,erichson2020shallow}.
With the time-varying treatment of weights, it is anticipated that the model can reconstruct new states to follow the flow beyond the training data.

\begin{figure}
    \begin{center}
    \includegraphics[width=1\linewidth]{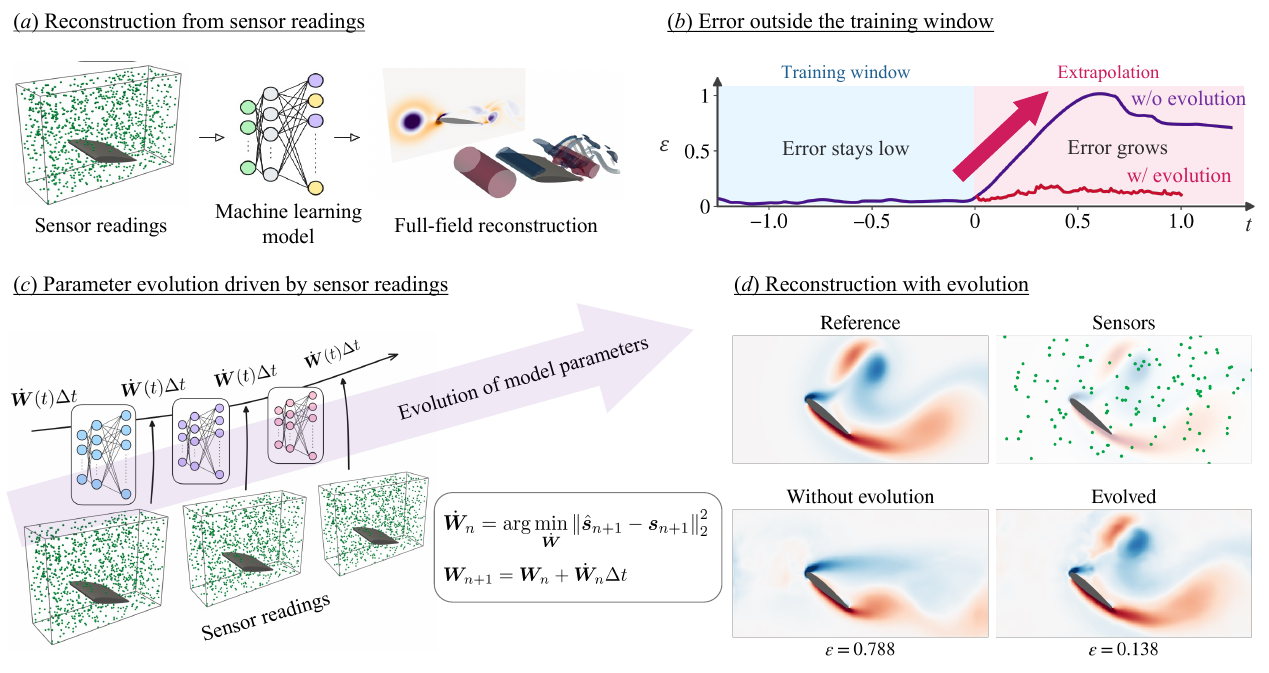}
    \end{center}
    \caption{
    Overview of the present study.
    (\textit{a}) Reconstruction of the global field from sensor readings with a machine-learning model.
    (\textit{b}) Relative $L_2$ error $\varepsilon$ for the two-dimensional vortex-gust-aerofoil interaction with $G = 2$, where the model is trained on the flow for $t \le 0$.
    (\textit{c}) Evolution of the model parameters $\bm{W}$ driven by the sensor readings.
    (\textit{d})~Vorticity fields at $t = 1$: the reference with the sensor locations, and the reconstructions without and with the evolution.
    }
    \label{fig1}
\end{figure}

To develop such a time-varying weighting model for transient global field reconstruction, this study partially incorporates the formulation of the evolutional deep neural network (EDNN)~\cite{du2021evolutional} into the current reconstruction.
The EDNN is designed to first train neural networks to reconstruct a flow state from given spatiotemporal coordinates with the flow field data, the governing equations, and the boundary conditions.
The trained model is then updated over time across the flow trajectory, so that the temporal change of the flow field can be accounted for inside the transient reconstruction process.

The EDNN-based analysis has been carried out for surrogate modeling of various partial differential equation problems, including some fluid mechanics examples~\cite{du2021evolutional,anderson2024fast,kim2025multi}.
While their formulation generally relies on the governing equations to update the weights or modes, this study considers evolving a reconstruction model with the sensor readings alone, as summarized in figure~\ref{fig1}.
In other words, updating the model needs neither full-field data nor the governing equations.
With a transient flow example of extreme vortex-aerofoil interactions, we show in this study that it is possible to reconstruct the transient flow by giving the dynamics to the weight distribution even if the latter stage of the transient trajectory is not included in the training process.
This suggests that the original high-dimensional transient flow dynamics can actually be described by lower-dimensional variables and time-varying modes if they are prepared accordingly.

The present paper is organised as follows.
Approaches for the current reconstruction technique are described in \S\ref{sec:approach}.
A transient flow example of the extreme vortex-gust-aerofoil interactions considered in this study is introduced in \S\ref{sec:flows}.
Results are presented in \S\ref{sec:results}.
Conclusions are remarked in \S\ref{sec:conclusion}.

\section{Approach}\label{sec:approach}

The objective of this study is to reconstruct a transient flow field from sensors beyond the training data in time.
This is achieved by evolving a reconstruction model with the sensor readings alone.
We first train the model with flow snapshots collected from an early stage of the transient dynamics to estimate the global flow field from sensor readings at arbitrary locations.
Once the flow enters new states in the test phase, the model parameters are correspondingly updated using information from the sensor readings.

Let $\bm{q}(\bm{x},t)$ be a flow field.
The flow is measured at times $t_n$ by $n_s$ sensors placed at $\mathcal{X}_n = \{\bm{x}_1(t_n), \dots, \bm{x}_{n_s}(t_n)\}$.
Denoting by $\mathcal{P}_n$ the restriction operator that extracts the values of a field at $\mathcal{X}_n$, the sensor readings at $t_n$ are expressed as $\bm{s}_n = \mathcal{P}_n \bm{q}(\bm{x},t_n) \in \mathbb{R}^{n_s n_c}$, where $n_c$ is the number of data attributes, e.g., $1$ for the two-dimensional vorticity and $3$ for the three-dimensional velocities.
The reconstruction model $\mathcal{F}$ estimates the global field ${\bm{q}}$ from the readings and the sensor locations,
\begin{equation}
  {\bm{q}}(\bm{x}, t_n) \approx \hat{\bm{q}}(\bm{x}, t_n) = \mathcal{F}(\bm{s}_n, \mathcal{X}_n; \bm{W}),
  \label{eq:model}
\end{equation}
where $\hat{\bm q}$ is the reconstructed field and $\bm{W}$ denotes the trainable parameters of the model.
The parameters $\bm{W}$ are usually fixed after training, whereas they are evolved over time in the present study.

\begin{figure}
    \begin{center}
    \includegraphics[width=1\linewidth]{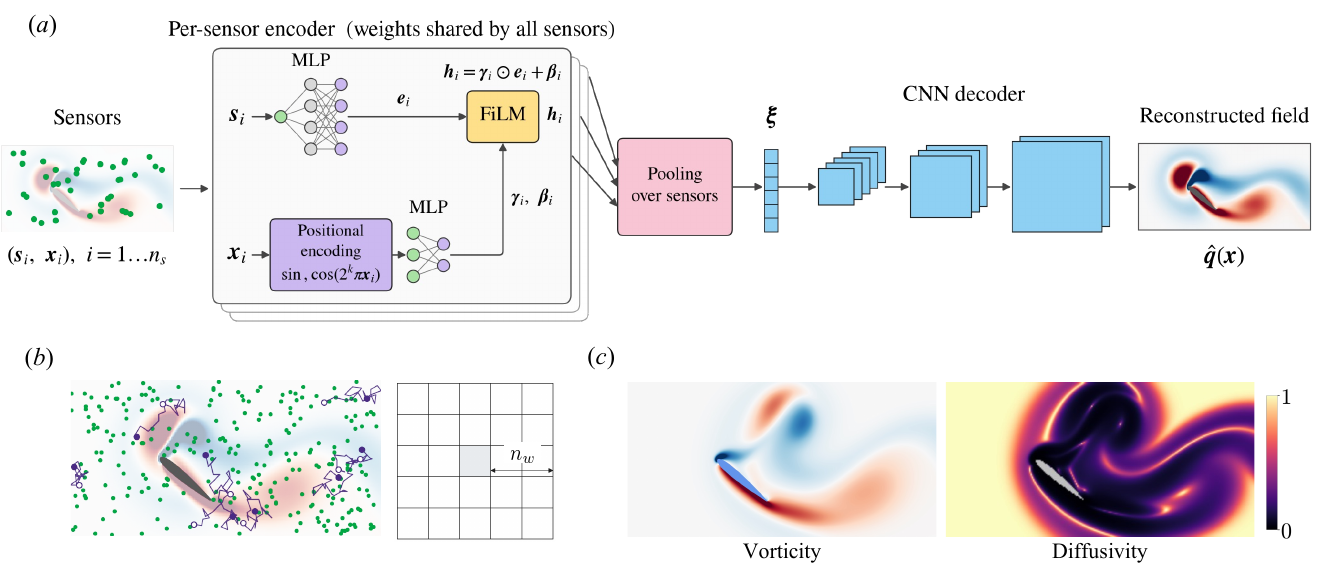}
    \end{center}
    \caption{
    (\textit{a}) Reconstruction model $\mathcal{F}$.
    Each reading $\bm{s}_i$ is mapped by a multilayer perceptron (MLP) to a feature $\bm{e}_i$, which is modulated as $\bm{h}_i = \bm{\gamma}_i \odot \bm{e}_i + \bm{\beta}_i$ by the encoded location $\bm{x}_i$ (FiLM).
    The features are pooled over the sensors into $\bm{\xi}$, which is decoded into the field by a convolutional neural network (CNN).
    (\textit{b}) Trajectories of $8$ sensors over $20$ steps from the open to the filled circles, with the sensor walk step $n_w$.
    (\textit{c}) Vorticity field and the diffusivity $\kappa$ of the smoothness penalty.
    }
    \label{fig2}
\end{figure}

We consider moving sensor locations over time such that $\mathcal{X}_n = \mathcal{X}_n(t)$.
This enables our model to learn how vortical structures evolve over time during the vortex gust-aerofoil interactions.
The current problem of the transient gust encounter will be detailed in section~\ref{sec:flows}.
The model reads the sensors at arbitrary locations by encoding each sensor from both its reading and its location, as illustrated in figure~\ref{fig2}(\textit{a}).
The sensor reading is mapped to a feature, which is scaled and shifted according to the location encoded with Fourier features \cite{tancik2020fourier,perez2018film}, so that the same reading gives a different feature at a different location.
With the encoder weights shared over all sensors, the features are pooled over the sensors by taking their mean and maximum \cite{zaheer2017deep}.

The pooled vector $\bm{\xi}$ does not depend on the order of the sensors to make a single model reconstruct the field from any sensor layout.
The vector $\bm{\xi}$ is then given to a convolutional neural network (CNN)-based decoder~\cite{lecun1998gradient}.
The CNN learns the relationship between $\bm{\xi}$ and the global field while preserving the spatial arrangement of the flow structures \cite{morimoto2021convolutional}.

Within the training window, the weight distribution $\bm{W}$ is fixed.
The reconstruction model ${\cal F}$ with this fixed weight ${\bm W}$ is trained on the global field information by minimising the loss function
\begin{equation}
  \mathcal{L}_0(\bm{W}) = \sum_{t_n \in \mathcal{T}_0}
  \left\| \mathcal{F}(\bm{s}_n, \mathcal{X}_n; \bm{W}) - \bm{q}(\bm{x}, t_n) \right\|_2^2,
  \label{eq:loss0}
\end{equation}
where $\mathcal{T}_0$ is the set of sampling times within the training window.
Since the sensors are moved during the test stage with the model evolution, the sensor locations $\mathcal{X}_n$ for the training window are drawn at random at every training epoch rather than fixed to a particular layout.
The trained model can thus read the sensors at new locations when the evolution begins.

For the latter stage of the transient process, we then consider updating the model weights over time for robust reconstruction across the transient flow dynamics, i.e., ${\bm W} = {\bm W}(t)$.
This time-varying weight is determined based on sensor measurements.
Denoting by $\hat{\bm{s}}_n(\bm{W}) = \mathcal{P}_n \mathcal{F}(\bm{s}_n, \mathcal{X}_n; \bm{W})$ the reconstruction evaluated at the sensor locations of $t_n$, the training loss is replaced by
\begin{equation}
  \mathcal{L}_n(\bm{W}) = \left\| \hat{\bm{s}}_n(\bm{W}) - \bm{s}_n \right\|_2^2
  \label{eq:loss}
\end{equation}
at every sampling time.

To evolve $\bm{W}(t)$, the parameters are updated with the forward Euler scheme,
\begin{equation}
  \bm{W}_{n+1} = \bm{W}_n + \dot{\bm{W}}_n \Delta t ,
  \label{eq:update}
\end{equation}
where $\Delta t = t_{n+1} - t_n$ and $\bm{W}_n = \bm{W}(t_n)$, and $\dot{\bm{W}}_n$ is determined such that $\bm{W}_{n+1}$ minimises $\mathcal{L}_{n+1}$.
Expanding the reconstruction at the sensor locations of $t_{n+1}$ about $\bm{W}_n$ gives
\begin{equation}
  \hat{\bm{s}}_{n+1}(\bm{W}_{n+1}) = \hat{\bm{s}}_{n+1}(\bm{W}_n) + \bm{J}_{n+1} \dot{\bm{W}}_n \Delta t + O(\| \Delta \bm{W}_n \|_2^2),
  \label{eq:taylor}
\end{equation}
where $\bm{J}_{n+1} = \partial \hat{\bm{s}}_{n+1} / \partial \bm{W}$ is the Jacobian of the reconstruction at the sensor locations with respect to the parameters, evaluated at $\bm{W}_n$, and $\Delta \bm{W}_n = \bm{W}_{n+1} - \bm{W}_n = \dot{\bm{W}}_n \Delta t$.
Substituting the expansion into $\mathcal{L}_{n+1}$ and neglecting the higher-order terms yields $\mathcal{L}_{n+1}(\bm{W}_{n+1}) = \| \bm{J}_{n+1} \dot{\bm{W}}_n - \bm{r}_{n+1} \|_2^2 \Delta t^2$, and the time derivative of the parameters is obtained from the least-squares problem
\begin{equation}
  \dot{\bm{W}}_n = \arg\min_{\dot{\bm{W}}}
  \left\| \bm{J}_{n+1} \dot{\bm{W}} - \bm{r}_{n+1} \right\|_2^2,
  \label{eq:discrete}
\end{equation}
where
\begin{equation}
  \bm{r}_{n+1} = \frac{\bm{s}_{n+1} - \hat{\bm{s}}_{n+1}(\bm{W}_n)}{\Delta t}.
  \label{eq:residual}
\end{equation}
The reconstruction $\hat{\bm{s}}_{n+1}(\bm{W}_n)$ in the residual is obtained from the readings and the sensor locations at $t_{n+1}$ but with the parameters before the update.
The residual $\bm{r}_{n+1}$ is therefore the part of the readings that the model with the current parameters cannot follow as the flow develops, and the update reduces the residual.

The least-squares problem \eqref{eq:discrete} is solved at every time step.
Since the number of model parameters is large, the Jacobian $\bm{J}_{n+1}$ is not stored as a matrix.
Instead, the product of $\bm{J}_{n+1}$ with a vector and that of $\bm{J}_{n+1}^{\mathrm{T}}$ with a vector are computed by forward- and reverse-mode automatic differentiation \cite{baydin2018automatic}, respectively.
With the two products, the problem is solved using an iterative least-squares solver \cite{fong2011lsmr}, which uses the matrix only through its products with vectors.
The parameters are therefore updated at every time step without forming the Jacobian, whose size is the number of readings $n_s n_c$ times the number of model parameters.

The readings $\bm{s}_{n+1}$ in the residual are taken at the sensor locations $\mathcal{X}_{n+1}$, to which the sensors are moved from $\mathcal{X}_n$ to observe flow structures that form and are convected during the evolution.
Each sensor moves to a location chosen uniformly at random within $n_w$ grid cells of its current location in each direction and not occupied by the other sensors, as illustrated in figure~\ref{fig2}(\textit{b}).
The number of grid cells $n_w$, referred to as the sensor walk step, sets how far each sensor can move in one step, and $n_w = 0$ corresponds to fixed sensors.
As the sensors move, they sweep the domain over time and measure regions that fixed sensors do not observe.

However, the number of readings $n_s n_c$ at each time step is much smaller than the number of model parameters, leading the least-squares problem for $\dot{\bm{W}}_n$ to be underdetermined.
The field away from the sensors is thus not constrained by the readings.
The unconstrained part of the update can appear as errors in quiescent regions of the flow.
To suppress the errors, a smoothness term that preserves edges can be added as an option.
Denoting by $\hat{\bm{q}}_{n+1}(\bm{W}) = \mathcal{F}(\bm{s}_{n+1}, \mathcal{X}_{n+1}; \bm{W})$ the updated field, the penalty on its Laplacian is
\begin{equation}
  \mathcal{S}_{n+1}(\bm{W}) = \sum_{\bm{x}} \kappa(\bm{x}) \left| \nabla^2 \hat{\bm{q}}_{n+1}(\bm{x};\bm{W}) \right|^2,
  \label{eq:smooth}
\end{equation}
where the sum is taken over the grid points in the flow field, $\nabla^2$ is the discrete Laplacian in units of the grid spacing, and $\kappa(\bm{x})$ is a weight defined below.
The parameters $\bm{W}_{n+1}$ then minimise $\mathcal{L}_{n+1} + \lambda_s \mathcal{S}_{n+1}$ in place of $\mathcal{L}_{n+1}$, where $\lambda_s$ sets the strength of the penalty.
Both terms are linearised about $\bm{W}_n$ as in equation~\eqref{eq:taylor}, which gives the least-squares problem
\begin{equation}
  \dot{\bm{W}}_n = \arg\min_{\dot{\bm{W}}}
  \left\|
  \begin{bmatrix} \bm{J}_{n+1} \\[4pt] \sqrt{\lambda_s}\, \bm{K}^{1/2} \bm{D} \bm{H}_{n+1} \end{bmatrix} \dot{\bm{W}}
  -
  \begin{bmatrix} \bm{r}_{n+1} \\[4pt] -\sqrt{\lambda_s}\, \bm{K}^{1/2} \bm{D}\, \hat{\bm{q}}_{n+1}(\bm{W}_n) / \Delta t \end{bmatrix}
  \right\|_2^2 ,
  \label{eq:discrete_smooth}
\end{equation}
where $\bm{H}_{n+1} = \partial \hat{\bm{q}}_{n+1} / \partial \bm{W}$ is the Jacobian of the field evaluated at $\bm{W}_n$, $\bm{D}$ is the matrix of the discrete Laplacian, and $\bm{K}$ is the diagonal matrix of $\kappa(\bm{x})$.
The rows for the penalty constrain the field away from the sensors, where the readings alone do not.

The weight $\kappa(\bm{x})$ is the diffusivity used for edge-preserving image denoising \cite{perona1990scale},
\begin{equation}
  \kappa(\bm{x}) = \left[ 1 + \left( \frac{|\nabla \hat{\bm{q}}(\bm{x})|}{\sigma_s \tilde{g}_{\hat{\bm{q}}}} \right)^2 \right]^{-1},
  \label{eq:pm}
\end{equation}
evaluated with the field $\hat{\bm{q}} = \hat{\bm{q}}_{n+1}(\bm{W}_n)$ before the update, where $\tilde{g}_{\hat{\bm{q}}}$ is the median of $|\nabla \hat{\bm{q}}|$ over the domain.
The product $\sigma_s \tilde{g}_{\hat{\bm{q}}}$ is the threshold of the gradient magnitude that separates the regions to be smoothed from the edges to be preserved, and $\sigma_s$ gives the threshold relative to $\tilde{g}_{\hat{\bm{q}}}$.
Where $|\nabla \hat{\bm{q}}| \ll \sigma_s \tilde{g}_{\hat{\bm{q}}}$, as in the quiescent regions, $\kappa \approx 1$ and the Laplacian is penalised with the weight $\lambda_s$.
Where $|\nabla \hat{\bm{q}}| \gg \sigma_s \tilde{g}_{\hat{\bm{q}}}$, as at the edges of flow structures, $\kappa \ll 1$ and the penalty is weakened, as shown in figure~\ref{fig2}(\textit{c}).
The penalty therefore smooths the quiescent regions while preserving the edges.
The effect of the penalty on the reconstruction is examined in \S\ref{sec:gneg}, together with the choice of $\lambda_s$ and $\sigma_s$.
We refer to a sample code (\url{https://github.com/naganoman/evo-sens-recon}) for further details on the current machine-learning setup.

\section{Extreme vortex-gust-aerofoil interactions}\label{sec:flows}

\begin{figure}
    \begin{center}
    \includegraphics[width=1\linewidth]{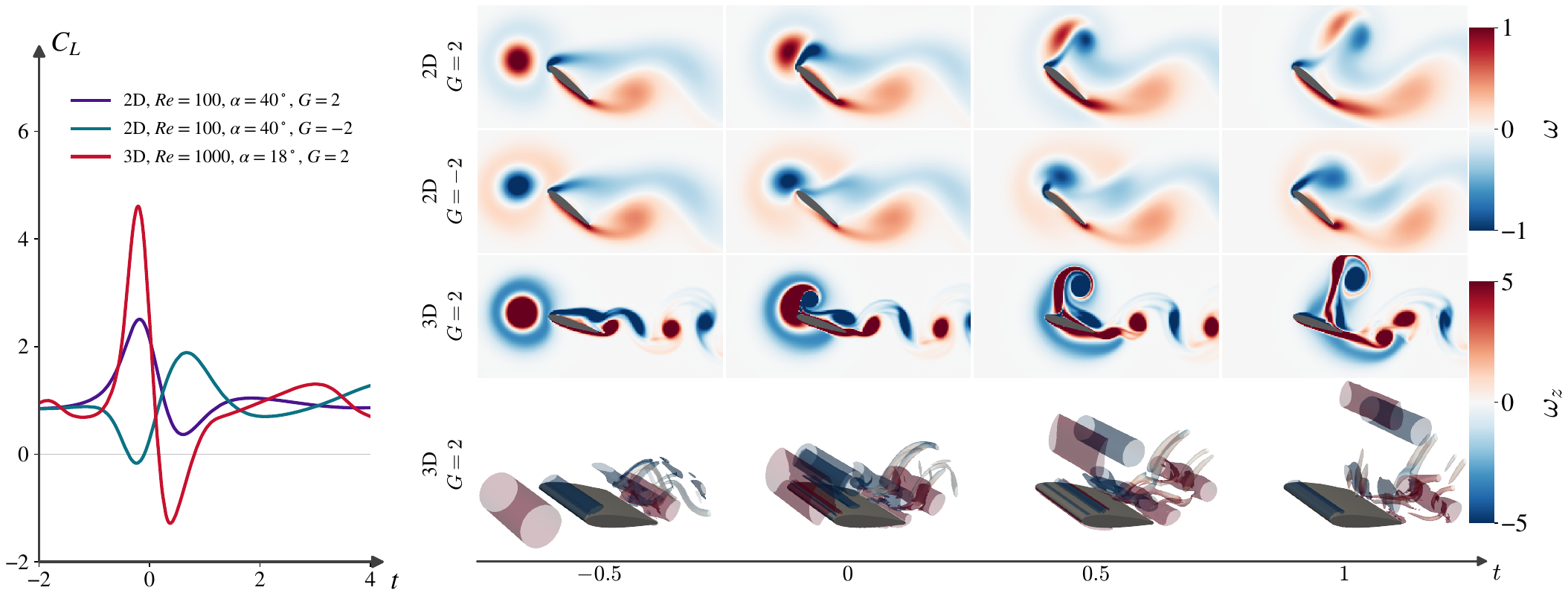}
    \end{center}
    \caption{
    Extreme vortex-gust-aerofoil interactions.
    Left: lift coefficient $C_L$.
    Right: vorticity fields $\omega$ of the two-dimensional flows with $G = 2$ and $-2$, and the spanwise-averaged $\omega_z$ and isosurfaces of the $Q$-criterion ($Q = 10$) coloured by $\omega_z$ of the three-dimensional flow.
    }
    \label{fig3}
\end{figure}

To examine whether a model evolved with sensor readings alone reconstructs a transient flow beyond the training data, we consider extreme vortex gust-aerofoil interactions, as depicted in figure~\ref{fig3}.
A vortex gust convected by the free stream encounters a NACA0012 aerofoil, experiencing sharp, drastic excitation of aerodynamic forces \cite{fukami2023grasping,taira2026extreme}.
Correspondingly, the flow states vary massively over time through the interaction process, which is hence regarded as a good testbed for the current study.
The evolving model in this study is trained on the flow before the gust encounter and then evolved with the sensor readings after it.

We consider three examples of extreme vortex-gust encounters: a two-dimensional flow with 1. a positive and 2. a negative vortex gust at a chord-based Reynolds number $Re \equiv u_\infty c/\nu = 100$, and 3. a three-dimensional flow with a positive vortex disturbance at $Re = 1000$.
Here, $u_\infty$ is the free-stream velocity, $c$ is the chord length, and $\nu$ is the kinematic viscosity.
While we take the same magnitude of gust ratio $G$ for the two-dimensional cases that will be detailed later, they exhibit different interaction patterns over time, as presented in figure~\ref{fig3}.
The case with a positive gust shows separation, and the resulting vortex pair then moves upward, while that with a negative gust presents a somewhat milder interaction due to the same vorticity sign between the gust and the pre-existing structure near the leading edge.
These two cases enable the assessment of the present time-evolving model for such transient interaction dynamics.
Furthermore, the third case includes vortex stretching and compression over time, which are absent from the above two-dimensional scenarios.
Summarizing, the present examples cover not only different interaction dynamics due to the sign difference in the vortex gust but also three-dimensional flow characteristics.

Let us here explain how the present data sets are numerically produced.
The streamwise and vertical coordinates $x$ and $y$ have their origin at the leading edge of the aerofoil, and lengths, velocities and time are normalised by $c$, $u_\infty$ and $c/u_\infty$, respectively.
In each flow, a vortex gust is introduced upstream of the aerofoil at $(x, y) = (-2, 0)$ at $t = -2$ and is convected by the free stream to the leading edge at $t = 0$.
The gust is modelled with a Taylor vortex \cite{taylor1918dissipation}, whose rotational velocity is given by
\begin{equation}
  u_\theta = u_{\theta,\max} \frac{r}{R} \exp\left[ \frac{1}{2} \left( 1 - \frac{r^2}{R^2} \right) \right],
  \label{eq:taylor_vortex}
\end{equation}
where $r$ is the distance from the centre of the vortex and $R$ is the radius at which $u_\theta$ reaches its maximum $u_{\theta,\max}$.
The strength and the size of the vortex gust are given by the gust ratio $G \equiv u_{\theta,\max}/u_\infty$ and the diameter $D \equiv 2R$, and the present flows use $|G| = 2$ and $D = 0.5$.
Interactions with $|G| > 1$, in which the rotational velocity of the vortex gust exceeds the free-stream velocity, are classified as extreme aerodynamics \cite{fukami2023grasping,taira2026extreme}.
In extreme aerodynamics, the gust changes the flow around the aerofoil and the aerodynamic forces within a short time.
Without the gust, the aerofoil sheds vortices periodically in the current setting.
During the encounter, in contrast, vortices form from the aerofoil and interact with the vortex gust, and the resulting structures do not appear before the encounter.
The reconstruction after the encounter therefore becomes extrapolation beyond the training data.

The two-dimensional flows at $Re = 100$ and an angle of attack $\alpha = 40^\circ$ are taken from direct numerical simulations, which have been validated and verified \cite{fukami2023grasping,fukami2024transient}.
The two-dimensional flow without the gust is laminar and periodic.
The snapshots are given at an interval of $\Delta t = 0.01$ on a uniform grid with a spacing of $0.02$ over $x \in [-1.4, 3.4]$ and $y \in [-1.2, 1.2]$.
To follow how the vortices form and interact during the encounter, the vorticity is used as a variable of interest for the current reconstruction.

To assess the current model with three-dimensional flow structures, we consider $Re = 1000$ and $\alpha = 18^\circ$. 
The current angle of attack exceeds the critical angle of about $13^\circ$, above which the wake becomes three-dimensional \cite{gupta2023two}.
We use Nek5000 \cite{nek5000} for preparing the present datasets, which solves the incompressible Navier--Stokes equations with the spectral element method \cite{patera1984spectral}.
The basic setup follows that of Fukami et al.~\cite{fukami2025extreme}, who have performed numerical simulations for extreme vortex-gust-aerofoil interaction at $Re = 5000$.
The computational domain is discretised with a C-type mesh that extends to $20$ from the aerofoil.
We impose the periodic condition with spanwise extent of $1c$, capturing the three-dimensional flow
structures~\cite{kouser2021direct,rolandi2025biglobal}.

\begin{table}
  \centering
  \def~{\hphantom{0}}
  \begin{tabular}{lcccccccc}
    \toprule
    & $N_\mathrm{node}$ & $\bar{C}_L$ & $C_{L,\mathrm{rms}}$
    & $\bar{C}_D$ & $C_{D,\mathrm{rms}}$ & $St$ & $L_z$ & Note \\
    \midrule
    Regular & ~$8.49 \times 10^6$ & 0.763 & 0.111 & 0.354 & 0.0150 & 0.614 & 1 & \\
    Fine    & $16.6 \times 10^6$ & 0.755 & 0.104 & 0.348 & 0.0160 & 0.602 & 1 & \\
    Finer   & $24.8 \times 10^6$ & 0.755 & 0.104 & 0.348 & 0.0160 & 0.602 & 1 & \\
    \midrule
    Kouser et al.\ \cite{kouser2021direct}
    & & 0.70~ & & 0.33~ & &       & 4 & 3D simulation \\
    Kouser et al.\ \cite{kouser2021direct}
    & & 0.85~ & & 0.39~ & &       & 4 & 2D simulation \\
    Gupta et al.\ \cite{gupta2023two}
    & & 0.86~ & & 0.39~ & & 0.61~ & 1 & 2D simulation \\
    \bottomrule
  \end{tabular}
  \par\vspace{6pt}
  \caption{
  Time-averaged and root-mean-square lift and drag coefficients
  and the Strouhal number of the three-dimensional flow at
  $Re = 1000$ and $\alpha = 18^\circ$ without the gust,
  for three meshes with $N_\mathrm{node}$ grid points.
  }
  \label{tab:mesh}
\end{table}

\begin{table}
  \centering
  \def~{\hphantom{0}}
  \begin{tabular}{lccccccc}
    \toprule
    & & \multicolumn{2}{c}{Maximum lift}
      & \multicolumn{2}{c}{Minimum lift}
      & \multicolumn{2}{c}{Maximum drag} \\
    \cmidrule(lr){3-4}
    \cmidrule(lr){5-6}
    \cmidrule(lr){7-8}
    & $N_\mathrm{node}$
    & $C_{L,\max}$ & $t_{L,\max}$
    & $C_{L,\min}$ & $t_{L,\min}$
    & $C_{D,\max}$ & $t_{D,\max}$ \\
    \midrule
    Regular & ~$6.04 \times 10^6$
    & 4.61 & $-0.207$ & $-1.29$ & 0.375 & 1.44 & $-0.150$ \\
    Fine    & $16.6 \times 10^6$
    & 4.61 & $-0.207$ & $-1.28$ & 0.375 & 1.44 & $-0.150$ \\
    Finer   & $35.2 \times 10^6$
    & 4.61 & $-0.207$ & $-1.28$ & 0.376 & 1.44 & $-0.149$ \\
    \bottomrule
  \end{tabular}
  \par\vspace{6pt}
  \caption{
  Extrema of the lift and drag coefficients and their times $t$
  in the three-dimensional flow at $Re = 1000$ and
  $\alpha = 18^\circ$ with the gust of $G = 2$,
  for three meshes with $N_\mathrm{node}$ grid points.
  }
  \label{tab:mesh_gust}
\end{table}

The three-dimensional simulation is verified and validated with the lift and drag coefficients, $C_L \equiv F_L / (\rho u_\infty^2 c / 2)$ and $C_D \equiv F_D / (\rho u_\infty^2 c / 2)$, where $F_L$ and $F_D$ are the lift and drag forces per unit span and $\rho$ is the density.
The computations are performed with three different spatial resolutions, referred to as regular, fine, and finer.
Without the gust, the time-averaged and root-mean-square lift and drag coefficients and the Strouhal number converge as the number of grid points increases, as listed in table~\ref{tab:mesh}.
The Strouhal number agrees with the two-dimensional simulations of Gupta et al.~\cite{gupta2023two}.
The time-averaged lift and drag coefficients are smaller than those of the two-dimensional simulations of Kouser et al.~\cite{kouser2021direct} and Gupta et al.~\cite{gupta2023two}, and are close to the three-dimensional values of Kouser et al.~\cite{kouser2021direct}.
Above the critical angle, the vortices shed from the aerofoil vary along the span, and two-dimensional simulations do not represent this variation.
The smaller coefficients are attributed to this three-dimensionality of the wake, in which the shed vortices lose their spanwise coherence and induce weaker forces on the aerofoil.
With the gust, the extrema of the lift and drag coefficients agree between the fine and the finer meshes to within $0.1\%$ and occur at nearly the same times, as listed in table~\ref{tab:mesh_gust}.
The fine mesh thus reasonably resolves flow fields while providing the aerodynamic forces both without and with the gust.

For the three-dimensional analysis, we aim to reconstruct the three velocity components $(u, v, w)$ and evaluate $\omega_z$ and $Q$ to examine how the three-dimensionality of the flow can be captured over the transient dynamics.
Here, $\omega_z$ is the spanwise vorticity, and $Q$ is the second invariant of the velocity gradient tensor, whose positive regions identify vortex tubes \cite{hunt1988eddies}.
The snapshots of the fine mesh are interpolated at an interval of $\Delta t = 0.01$ onto a uniform grid with a spacing of $0.02$ over $x \in [-1, 2]$, $y \in [-0.75, 1.5]$ and $z \in [0, 1]$.

Let us introduce the current two- and three-dimensional vortex-gust-aerofoil interactions.
For all the cases, the lift coefficient departs from that of the flow without the gust and reaches its extremum at $t \approx -0.2$ as the vortex gust approaches the leading edge, as shown in figure~\ref{fig3}.
In both the two- and three-dimensional flows, the counter-clockwise vortex gust with $G = 2$ raises $C_L$ sharply as it impinges near the leading edge, whereas the clockwise vortex gust with $G = -2$ lowers it.
The extremum is followed by a secondary peak in the opposite direction, during which a vortex forms from the leading edge and interacts with the gust.

For $G = 2$, the vortex formed from the leading edge rotates in the direction opposite to the vortex gust, and the two vortices are paired and convected away from the aerofoil.
The pairing appears in both the two- and three-dimensional flows, as seen in the spanwise-averaged $\omega_z$. 
In contrast, the vortex formed from the leading edge for $G = -2$ rotates in the same direction as the vortex gust, and the two vortices merge above the leading edge.

While the general convection trend of the separating structures is similar between the two- and three-dimensional cases for $G=2$, the three-dimensional flow involves additional complexities of how the extremely strong gust interacts with three-dimensional vortex cores and rib structures.
As a result, this exhibits a sharper excitation of lift response, as presented in figure~\ref{fig3}.
The present flows enable a comprehensive analysis of whether the evolved model follows the vortices that form and are paired or merged, and their variation along the span.
Note again that none of the flow events emerging after the gust encounter are included during the training process of the current evolutional machine-learning-based flow reconstruction.

\section{Results and discussion}\label{sec:results}

To examine whether the current time-evolving model reconstructs vortical structures absent from the training data, we compare reconstructions with and without evolution for vortex-gust-aerofoil interactions.
The models used for the present analysis are trained on the flow before the encounter, and then evolved with the sensor readings after it for the baseline analysis.
The dependence of the reconstruction performance on the time window for training is examined later.

With the two-dimensional flows, we assess whether the evolved model follows the paired and the merged vortical structures formed after the encounter and how the sensor layout and the penalty term influence the reconstruction.
The flow in the three-dimensional domain is further considered to examine the reconstruction for three-dimensional rib and shear structures and robustness against noise in the sensor readings.

\subsection{Two-dimensional flow with a positive vortex gust}\label{sec:gpos}

\begin{figure}
    \begin{center}
    \includegraphics[width=1\linewidth]{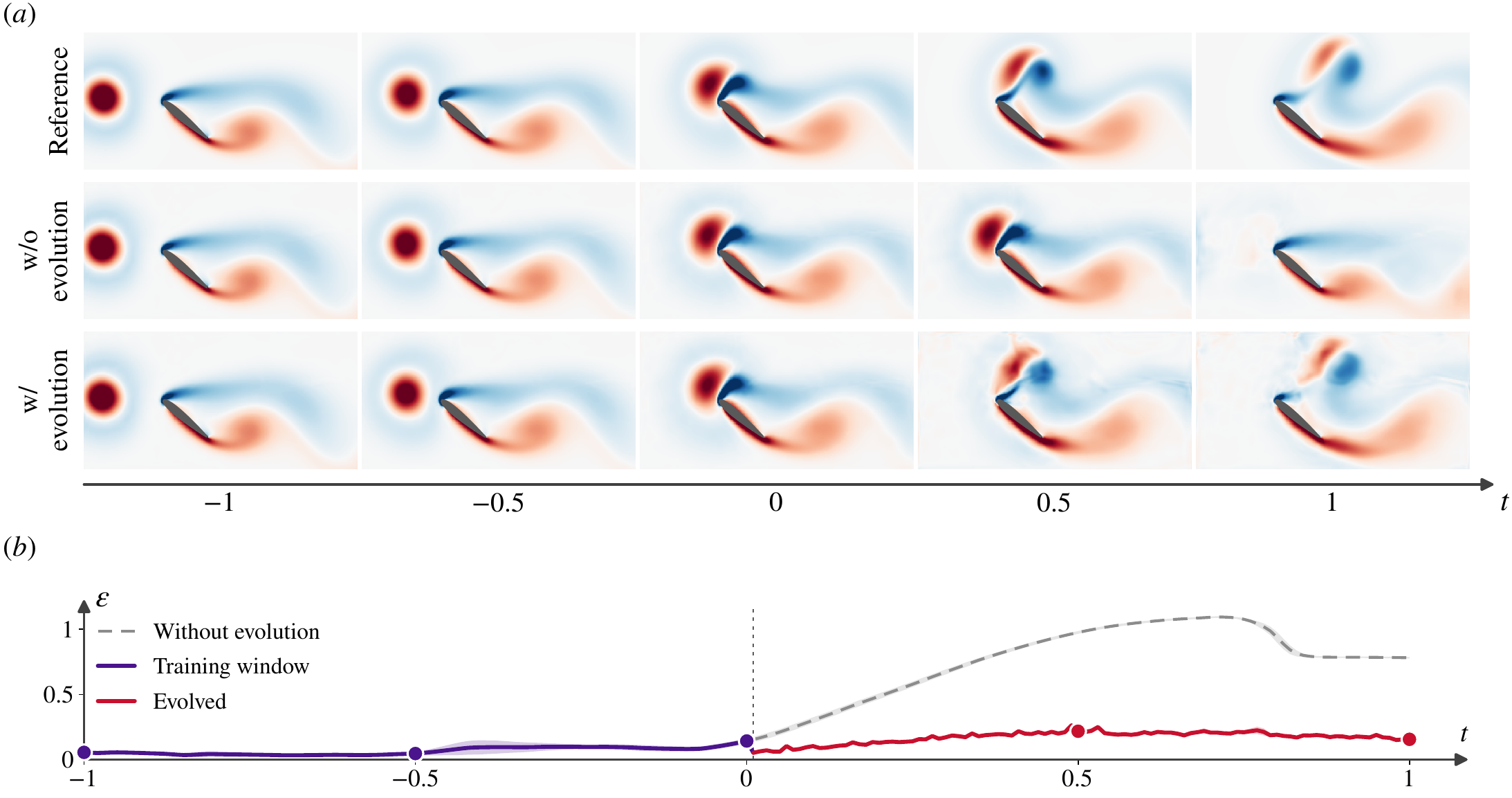}
    \end{center}
    \caption{
    Reconstruction of the two-dimensional flow with $G = 2$, $n_s = 128$ and $n_w = 64$.
    (\textit{a}) Vorticity fields of the reference and the reconstructions.
    (\textit{b}) Mean and standard deviation of the relative $L_2$ error $\varepsilon$ without and with the evolution over five models trained with different cross-validation folds.
    }
    \label{fig4}
\end{figure}

Here, we first consider the two-dimensional vortex-gust-aerofoil interaction with $G = 2$.
As the vortex gust reaches the leading edge, the gust induces massive separation from the periodic vortex shedding.
The paired vortical structures then move upward and downstream away from the aerofoil.
The model is trained with snapshots sampled from the stage before this change and then evolved with the sensor readings after it.
We examine whether the evolved model captures the paired structures, which do not appear in the training data.

Let us compare the reconstructions without and with the evolution, as shown in figure~\ref{fig4}.
The model is built from the flow over $t \in [-2, 0]$ and is evolved over $t \in (0, 1]$.
The number of sensors is set to $n_s = 128$, moving by up to $n_w = 64$ grid cells in each direction at every time step.
After the encounter at $t = 0$, the model without evolution produces flow states similar to those within the training window.
This is because the model does not recognize the presence of the paired structures formed due to the gust encounter, as presented in figure~\ref{fig4}(\textit{a}).
By giving the sensor readings to the model weights, the model accurately reconstructs the transient events without the full field information.

The difference of the reconstructed field from the reference is quantified with the relative $L_2$ error $\varepsilon(t) = \| \hat{\bm{q}}(\bm{x},t) - \bm{q}(\bm{x},t) \|_2 / \| \bm{q}(\bm{x},t) \|_2$.
Its temporal trace is depicted in figure~\ref{fig4}(\textit{b}).
The error of the model without evolution increases as the paired vortices form and leave the aerofoil, whereas that of the evolved model remains close to the level before the encounter.
Although the training data contain only the gust approaching the aerofoil, the sensor readings enable the model to reconstruct the flow after the gust reaches the leading edge.
These results suggest that the bases inside the present machine-learning model can be accordingly updated for accurate reconstruction even with the sensor information only.

\begin{figure}[t]
    \begin{center}
    \includegraphics[width=1\linewidth]{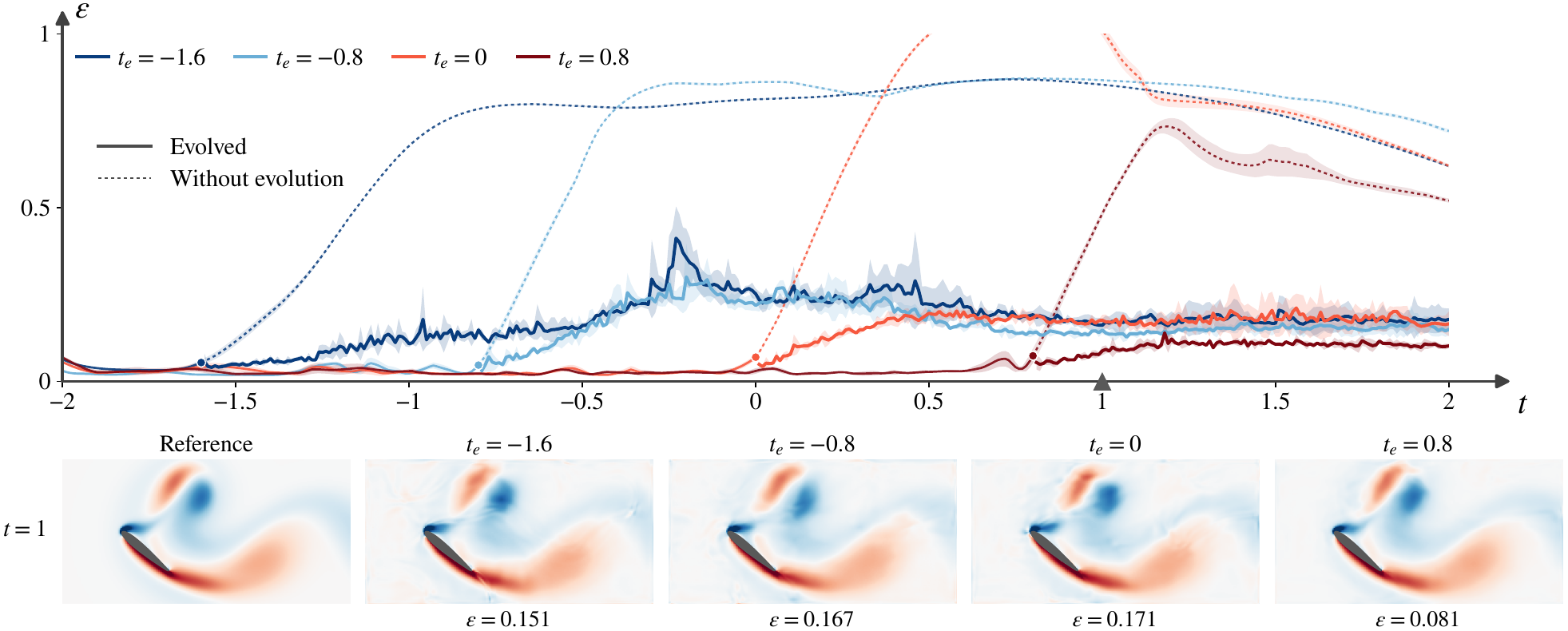}
    \end{center}
    \caption{
    Dependence of the reconstruction on the end of the training window $t_e$ for $G = 2$.
    Top: relative $L_2$ error $\varepsilon$ without (dotted) and with (solid) the evolution for $t_e$ marked by the circles, with the mean and standard deviation over five models and three sensor walks, respectively.
    Bottom: vorticity fields of the reference and the reconstructions with the evolution at $t = 1$, with $\varepsilon$ underneath each reconstruction.
    }
    \label{fig5}
\end{figure}

\begin{figure}[htbp]
    \begin{center}
    \includegraphics[width=1\linewidth]{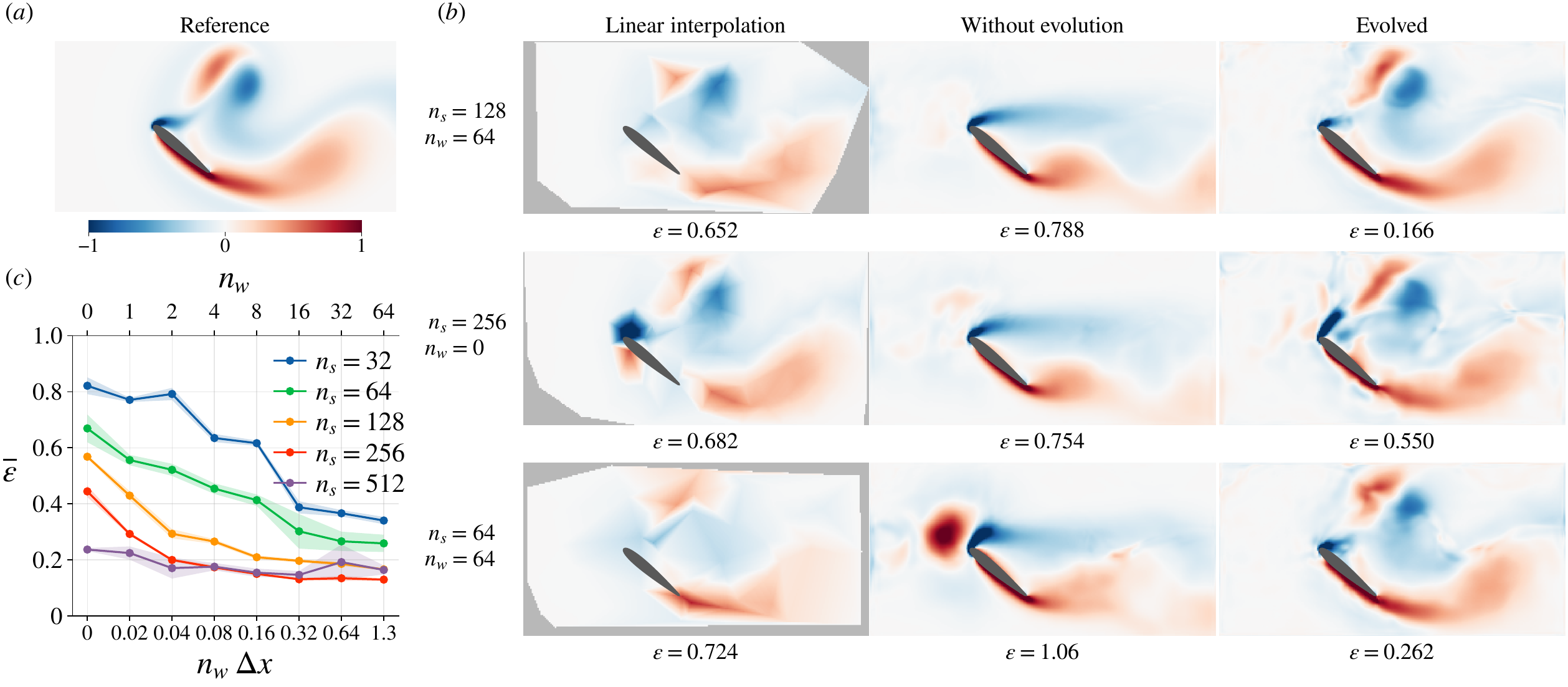}
    \end{center}
    \caption{
    Dependence of the reconstruction on the number of sensors $n_s$ and the sensor walk step $n_w$ for $G = 2$.
    (\textit{a}) Reference vorticity field at $t = 1$.
    (\textit{b}) Reconstructed vorticity fields at $t = 1$, where the grey regions lie outside the convex hull of the sensors.
    (\textit{c}) Error $\bar{\varepsilon}$ averaged over $t \in (0, 1]$, with the mean and standard deviation over five models trained with different cross-validation folds.
    The grid spacing is $\Delta x = 0.02$.
    }
    \label{fig6}
\end{figure}

The training window considered above ends when the gust reaches the leading edge, and thus the training data contain the approaching gust.
We then vary the end of the training window, denoted by $t_e$, and evolve the model trained on each window.
For this analysis, the spatial domain is truncated upstream so that the earliest training window ends before the vortex gust enters the domain and contains the periodic vortex shedding alone.
This enables examining whether the evolved model reconstructs the flow after the encounter when the training data do not include the approaching gust.

The dependence of the flow reconstruction on the end timing $t_e$ is examined in figure~\ref{fig5}, with the domain truncated to $x \ge -1$.
For every $t_e$, the error of the model without evolution drastically rises after $t_e$ and remains large.
In contrast, the error growth for the evolved model is much less, suggesting successful reconstruction across the transient dynamics.

As $t_e$ is moved earlier, the training data contain less information about the approaching vortex gust, yet the errors of the evolved models for $t_e \le 0$ approach a common level after the encounter.
In the vorticity fields at $t = 1$, the paired vortices convected downstream are reproduced for every $t_e$.
In particular for $t_e = -1.6$, the present time-evolving model reconstructs the flow well despite the fact that the training window ends before the vortex gust enters the domain at $t \approx -1.3$.
In other words, the evolution does not require the vortex gust in the training data, and the sensor readings enable a model trained on the periodic vortex shedding to be applied to the encounter with the vortex gust.

Let us next examine how the number and the motion of the sensors can impact the evolution.
We vary the number of sensors $n_s$ from $32$ to $512$ and the sensor walk step $n_w$ from $0$ to $64$, where $n_w = 0$ corresponds to fixed sensors.
Fixed sensors read the flow at the same locations throughout the evolution, whereas moving sensors read it at different locations over time, so that the model is updated with the readings over a larger part of the domain.

We compare the reconstructions by the linear interpolation and by the nonlinear machine-learning models without and with the evolution, as exhibited in figures~\ref{fig6}(\textit{a}) and (\textit{b}).
The evolved model reproduces the cores of the paired vortices, which neither the linear interpolation nor the model without evolution captures.
For fixed sensors with $n_w = 0$, artifacts appear in the quiescent regions away from the paired vortices, whereas moving sensors with $n_w = 64$ yield fewer artifacts, even with a smaller number of sensors.
The motion of the sensors can thus reduce such non-physical artifacts for the current evolutional machine-learning-based flow reconstruction.

The reduction of the artifacts is also assessed with the error $\bar{\varepsilon}$ averaged after the encounter, as shown in figure~\ref{fig6}(\textit{c}).
The error decreases as $n_s$ and $n_w$ increase, and moving sensors yield a smaller error than a larger number of fixed sensors.
The effect of the motion, however, saturates at a smaller $n_w$ as $n_s$ increases.
This is likely because a larger number of sensors already read the flow over a large part of the domain with little motion.
The motion of the sensors in time compensates for their number in space when evolving the model for transient aerodynamic flows.

\subsection{Two-dimensional flow with a negative vortex gust}\label{sec:gneg}

\begin{figure}
    \begin{center}
    \includegraphics[width=1\linewidth]{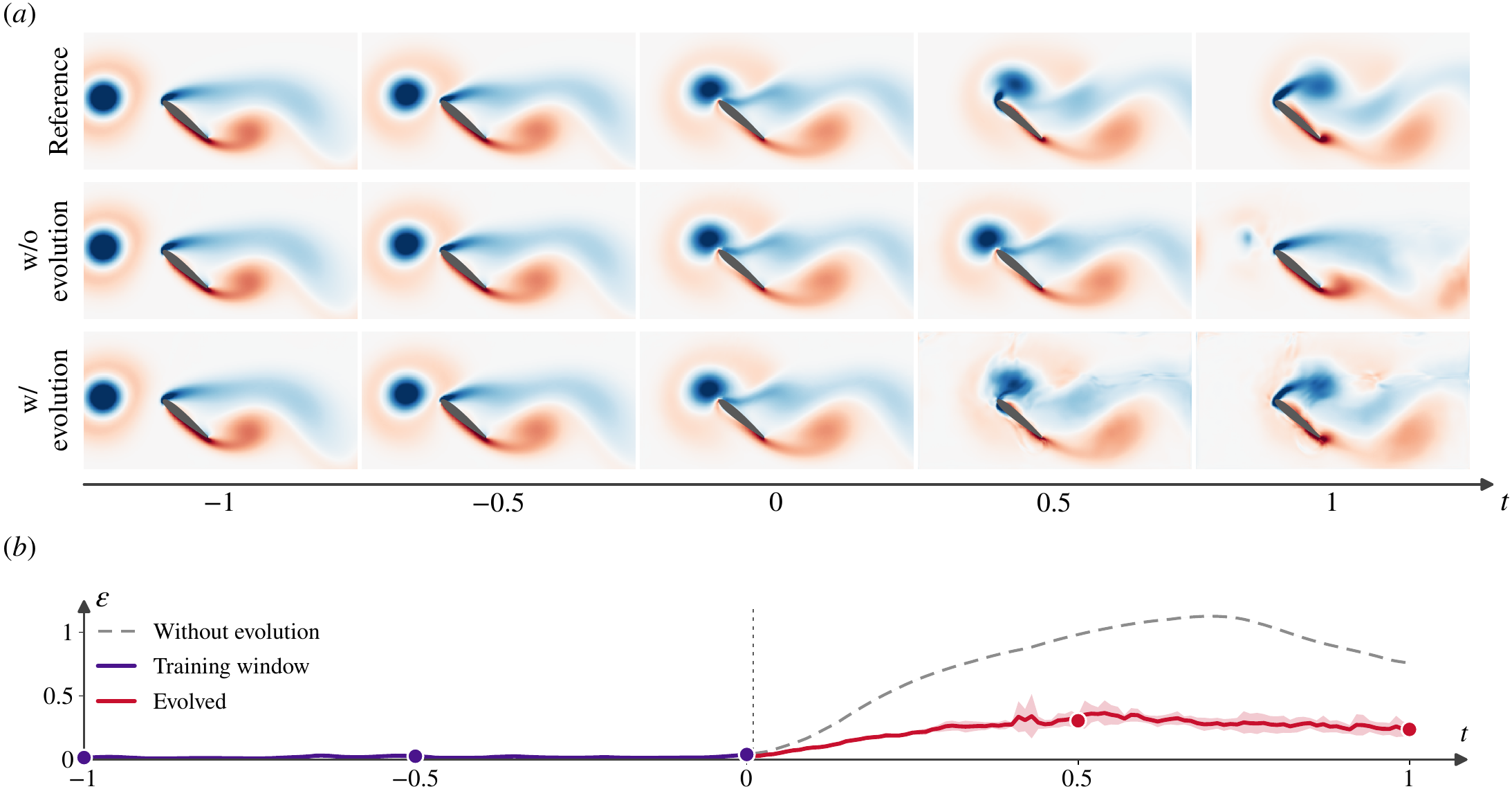}
    \end{center}
    \caption{
    Reconstruction of the two-dimensional flow with $G = -2$, $n_s = 128$ and $n_w = 64$.
    (\textit{a}) Vorticity fields of the reference and the reconstructions.
    (\textit{b}) Relative $L_2$ error $\varepsilon$ without and with the evolution, with the mean and standard deviation of the latter over five sensor walks with different random seeds.
    }
    \label{fig7}
\end{figure}

We next consider the two-dimensional vortex-gust-aerofoil interaction with $G = -2$.
As discussed in section~\ref{sec:flows}, the gust and the structures formed from the leading edge in this negative gust encounter merge and stay above the leading edge, unlike the drastic separation observed for $G = 2$.
The case with $G = -2$ enables us to examine whether the evolved model with the sensor readings captures a distinct interaction in which the interacting vortices remain near the aerofoil and move toward the wake region.

The reconstructions for the negative vortex-gust encounter are compared in figure~\ref{fig7}.
The reconstructed field without evolution retains the gust in front of the leading edge at $t = 0.5$, and a gust-like artifact appears at $t = 1$.
In contrast, the reconstruction with evolution follows the merged vortex above the leading edge.
Analogous to the positive gust scenario, the error of the non-evolved model increases after the encounter, whereas that of the evolved model remains low.
This implies that such distinct interaction dynamics can be reconstructed with the present evolutional machine-learning approach.

In addition to being capable of reconstructing unsteady flow structures such as gusts, it is also important to accurately identify the region in which there are no structures or less unsteadiness~\cite{zhong2023sparse}.
In response, we examine the reconstruction of the quiescent portion away from the merged vortex.
The reconstruction of the merged vortex by the evolved model contains errors mainly at the edges of the vortex, where the vorticity varies sharply.
Errors can generally appear in the quiescent regions, because the readings at each time step constrain the field only near the sensors.
For such a scenario, the smoothness penalty in equation~\eqref{eq:smooth} play an important role in suppressing errors in the quiescent regions by smoothing the field away from the merged vortex.

\begin{figure}
    \begin{center}
    \includegraphics[width=1\linewidth]{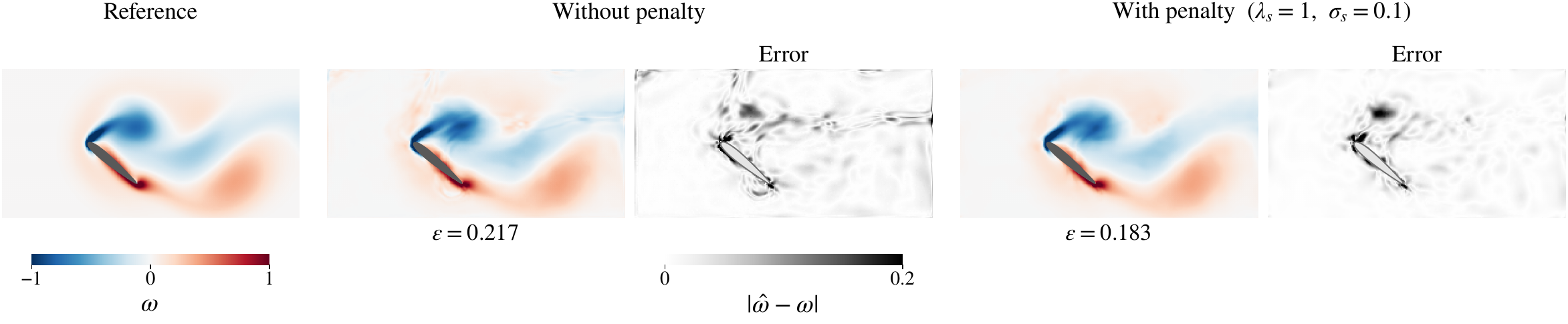}
    \end{center}
    \caption{
    Reconstruction without and with the smoothness penalty at $t = 1$ for $G = -2$ with $n_s = 128$ and $n_w = 64$.
    The reconstructed vorticity fields are shown with their absolute errors $|\hat{\omega} - \omega|$.
    }
    \label{fig8}
    \vspace{1em}
    \begin{center}
    \includegraphics[width=1\linewidth]{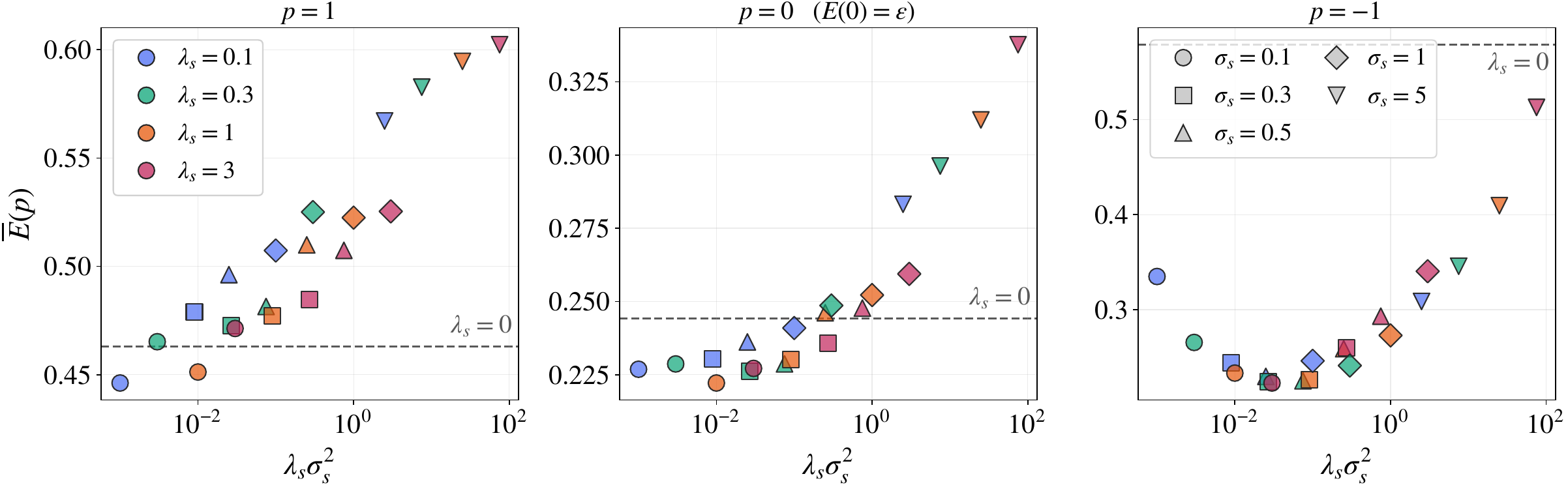}
    \end{center}
    \caption{
    Dependence of the weighted errors $\bar{E}(p)$ on the smoothness penalty for $G = -2$, $n_s = 128$ and $n_w = 64$.
    The errors for $p = 1$, $0$ and $-1$ emphasise the edges of the vortices, the whole field and the quiescent regions, respectively.
    The values are averaged over $t \in (0, 1]$ and five sensor walks with different random seeds.
    }
    \label{fig9}
\end{figure}

The vorticity fields reconstructed without and with the penalty, $\lambda_s = 1$ and $\sigma_s = 0.1$, are compared in figure~\ref{fig8}.
The penalty reduces the errors in the quiescent regions, while the merged vortex and its edges are retained.
With the penalty, the errors remain mainly near the leading edge and at the edges of the merged vortex, where the vorticity still varies sharply.
To separate the errors at the edges of the merged vortex from those in the quiescent regions, the error is weighted with the gradient magnitude of the reference field,
\begin{equation}
  E(p) = \frac{\| \eta^p (\hat{\bm{q}} - \bm{q}) \|_2}{\| \eta^p \bm{q} \|_2},
  \qquad
  \eta(\bm{x}) = \frac{|\nabla \bm{q}(\bm{x})|}{\tilde{g}_{\bm{q}}},
  \label{eq:ep}
\end{equation}
where $\tilde{g}_{\bm{q}}$ is the median of $|\nabla \bm{q}|$.
The weighted error $E(1)$ emphasises the edges of the vortices, $E(-1)$ emphasises the quiescent regions, and $E(0) = \varepsilon$.
At the edges, where $|\nabla \hat{\bm{q}}| \gg \sigma_s \tilde{g}_{\hat{\bm{q}}}$, the diffusivity in equation~\eqref{eq:pm} of the smoothness penalty becomes $\kappa \approx (\sigma_s \tilde{g}_{\hat{\bm{q}}} / |\nabla \hat{\bm{q}}|)^2$, so that the penalty on the edges scales with $\lambda_s \sigma_s^2$.

The effect in varying $\lambda_s$ and $\sigma_s$ is studied, as depicted in figure~\ref{fig9}.
The penalty reduces the error $E(-1)$ in the quiescent regions for all $\lambda_s$ and $\sigma_s$ examined.
At the edges of the merged vortex, in contrast, the error $E(1)$ stays close to that without the penalty for small $\lambda_s \sigma_s^2$, where the edges are preserved, and increases with $\lambda_s \sigma_s^2$ as the edges are smoothed together with the quiescent regions.
Over the whole field, the error $E(0)$ is smaller than that without the penalty for small $\lambda_s \sigma_s^2$ and exceeds it for large $\lambda_s \sigma_s^2$.
The smoothness penalty with small $\lambda_s \sigma_s^2$ thus reduces the errors in the quiescent regions while retaining the merged vortex and its edges.
As a result, the penalty separates the merged vortex from the quiescent flow around it, so that the vortex is captured as a distinct structure during the evolution.

\subsection{Extreme vortex-gust encounter with three-dimensional aerodynamic flow structures}\label{sec:3d}

\begin{figure}
    \begin{center}
    \includegraphics[width=1\linewidth]{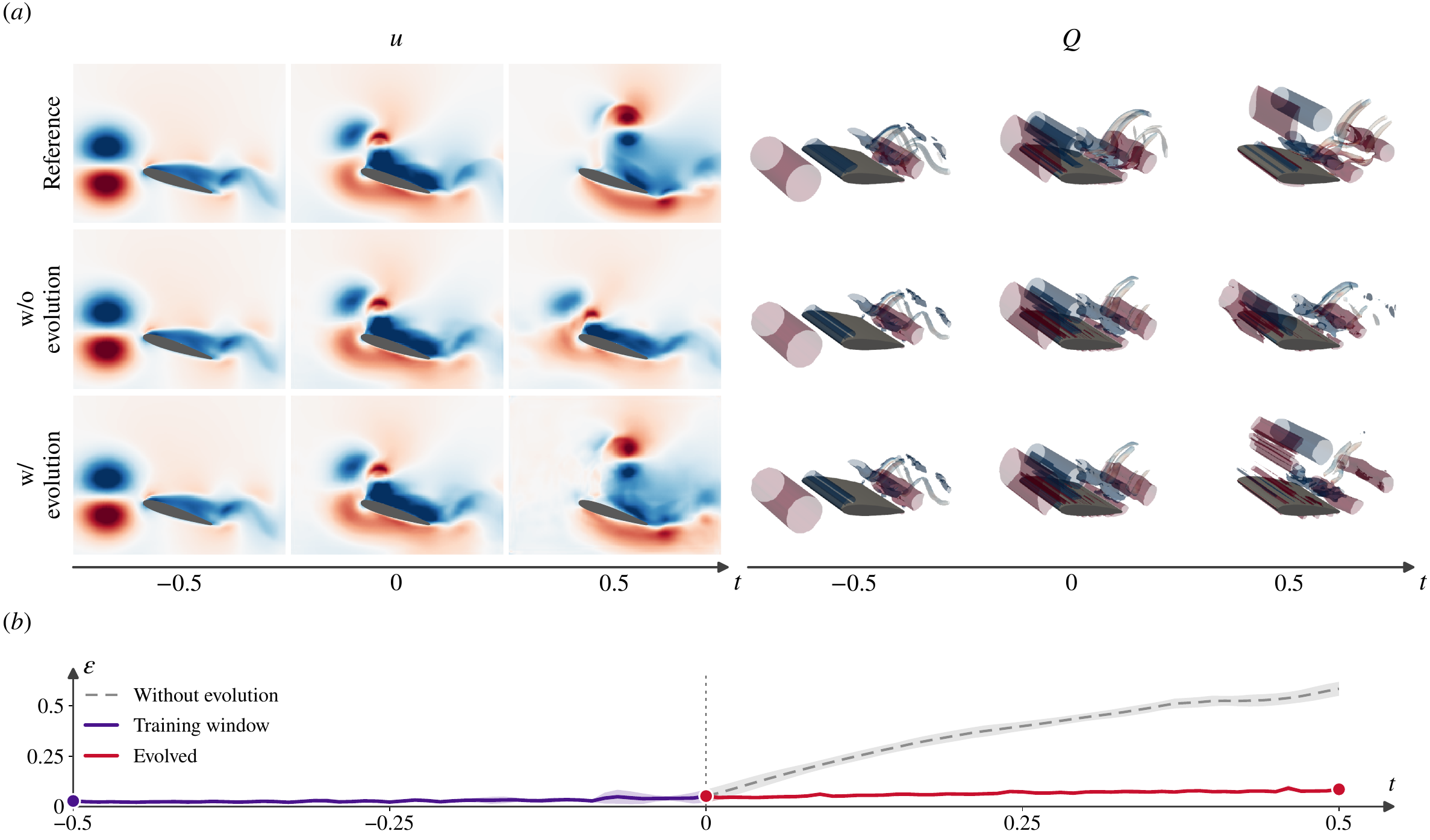}
    \end{center}
    \caption{
    Reconstruction of the three-dimensional flow with $n_s = 1024$ and $n_w = 64$.
    (\textit{a}) Mid-span slices of $u$ and isosurfaces of $Q = 10$ coloured by $\omega_z$ for the reference and the reconstructions.
    (\textit{b}) Mean and standard deviation of the relative $L_2$ error $\varepsilon$ of the velocity without and with the evolution over five models trained with different cross-validation folds.
    }
    \label{fig10}
\end{figure}

\begin{figure}
    \begin{center}
    \includegraphics[width=1\linewidth]{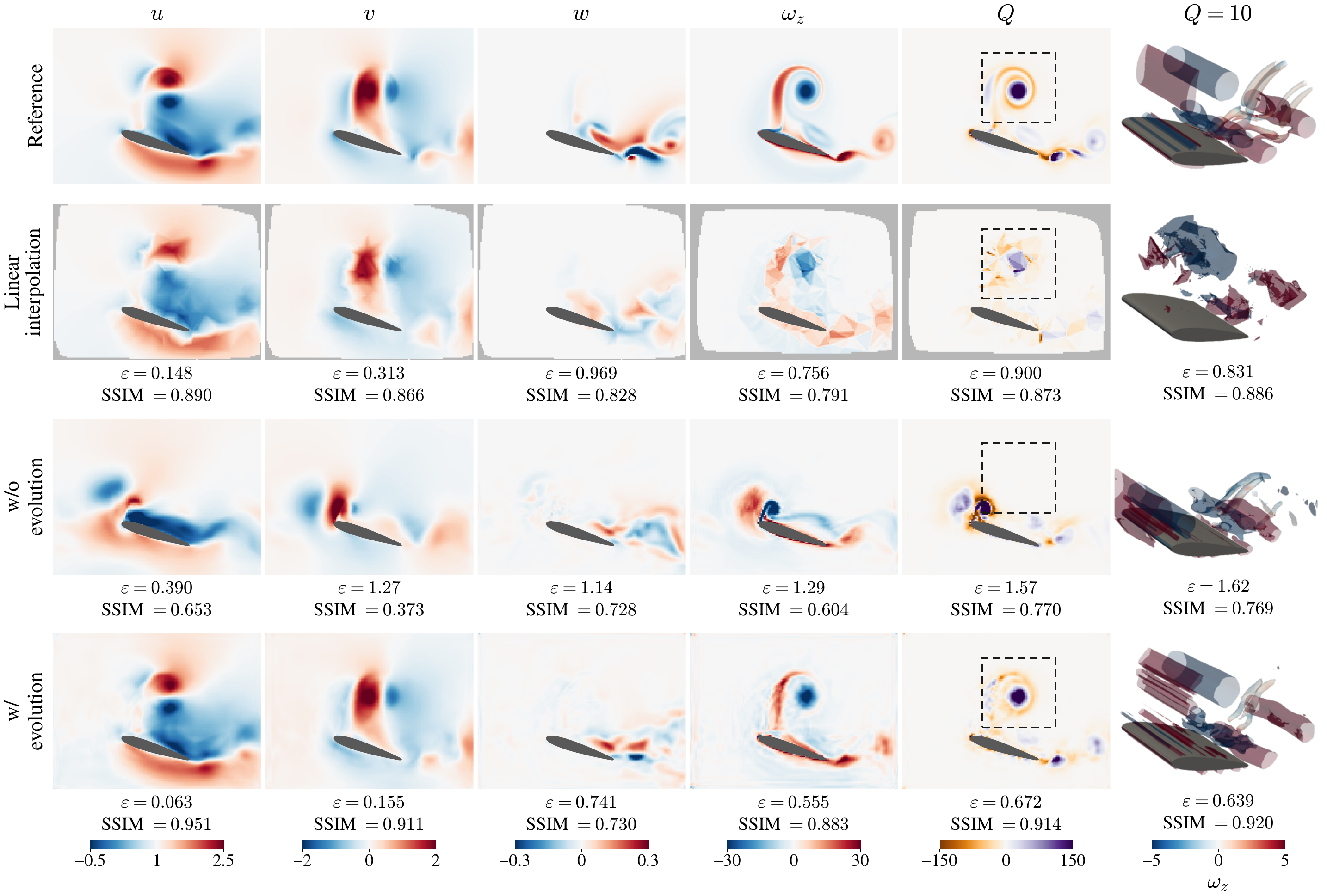}
    \end{center}
    \caption{
    Vortical structures in the three-dimensional flow at $t = 0.5$ with $n_s = 1024$ and $n_w = 64$.
    Mid-span slices and isosurfaces of $Q = 10$ coloured by $\omega_z$, where $\omega_z$ and $Q$ are computed from the velocity and the dashed boxes mark the vortex gust.
    The values of $\varepsilon$ and SSIM are evaluated on the slices and, for the isosurfaces, in the volume.
    The grey regions lie outside the convex hull of the sensors, inside which the values for the linear interpolation are evaluated.
    }
    \label{fig11}
\end{figure}

\begin{figure}
    \begin{center}
    \includegraphics[width=1\linewidth]{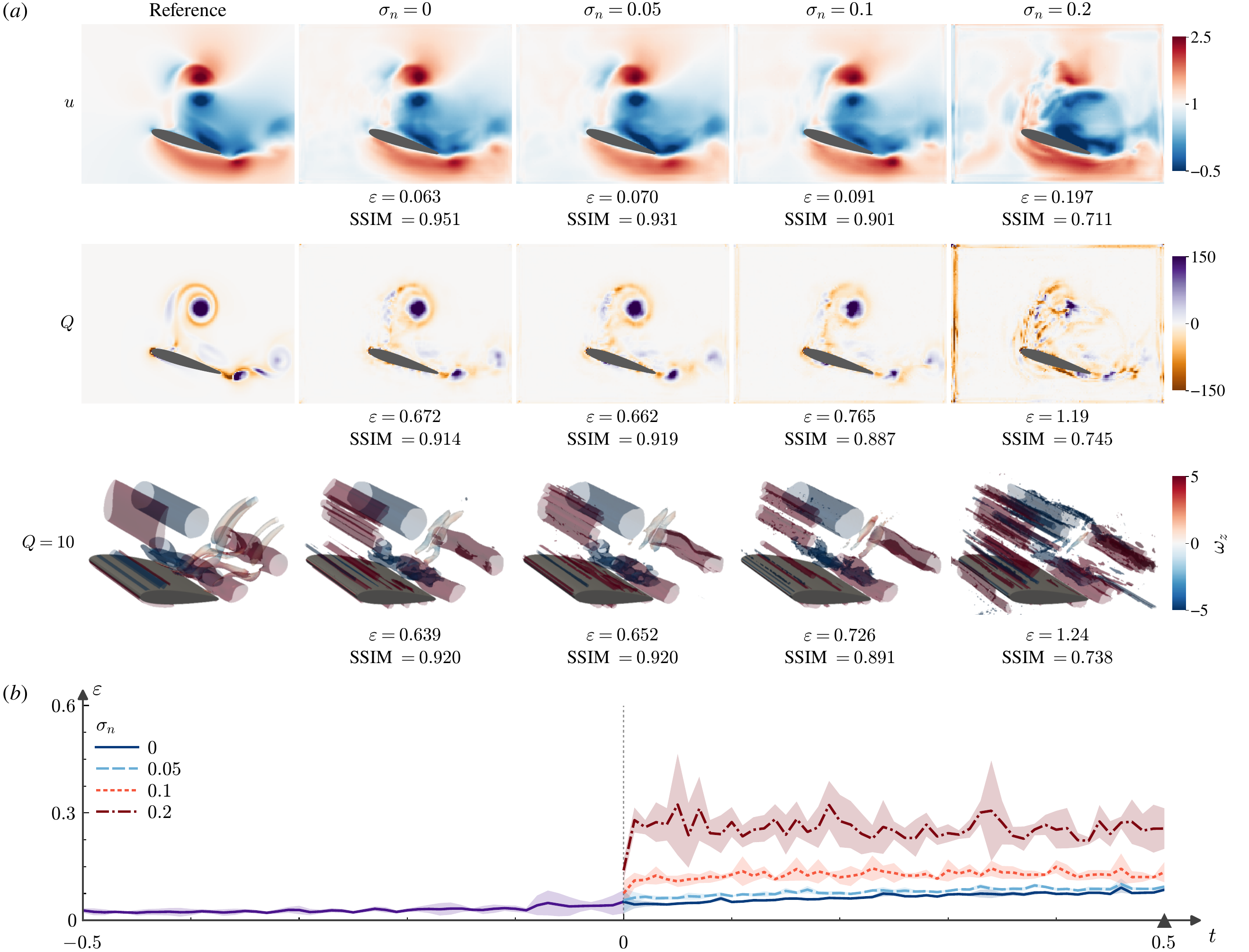}
    \end{center}
    \caption{
    Dependence of the reconstruction of the three-dimensional flow on the noise level $\sigma_n$ with $n_s = 1024$ and $n_w = 64$.
    (\textit{a}) Mid-span slices of $u$ and $Q$, and isosurfaces of $Q = 10$ coloured by $\omega_z$ at $t = 0.5$.
    (\textit{b}) Mean and standard deviation of the relative $L_2$ error $\varepsilon$ of the velocity over five models trained with different cross-validation folds.
    }
    \label{fig12}
\end{figure}

We further apply the proposed technique to an extreme vortex-gust aerofoil interaction in a three-dimensional domain at $Re = 1000$.
This example includes the wake containing rib structures varying along the span, which are absent from the two-dimensional flows.
Of interest here is whether the evolved model captures such three-dimensional structures even under a physically extrapolatory scenario with an idea of evolutional bases.

The three-dimensional reconstructed flow fields are shown in figure~\ref{fig10}.
The velocity fields $\{u, v, w\}$ are variables of interest in the data-driven reconstruction. 
The spanwise vorticity $\omega_z$ and the second invariant of the velocity gradient $Q$, which will be assessed later, are obtained from the reconstructed velocity fields.
The number of sensors is set to $n_s = 1024$, moving by up to $n_w = 64$ grid cells.
The model is trained on the flow over $t \in [-1, 0]$ and is evolved over $t \in (0, 0.5]$.
Although the number of sensors is greater than in the two-dimensional cases, we note that this number of 1024 corresponds to solely $0.122\%$ of the entire three-dimensional whole grid points.

In the mid-span slices of $u$ and the isosurfaces of $Q$ presented in figure~\ref{fig10}(\textit{a}), the model without evolution fails to represent the interaction and convection, producing structures similar to those before the encounter.
In contrast, the proposed evolutional model reconstructs the three-dimensional vortex tubes near the aerofoil and in the wake even for this extrapolatory scenario.
The error of the velocity without evolution increases after the encounter, whereas that of the evolved model remains close to the level within the training window, as depicted in figure~\ref{fig10}(\textit{b}).

Focusing on the moment at $t = 0.5$ when the drastic separation occurs after the gust impingement, the reconstructions are compared in detail, as shown in figure~\ref{fig11}.
In addition to the $L_2$ error norm that is sensitive to slight shifts of vortical structures~\cite{fukami2023super}, we consider the structural similarity index measure (SSIM)~\cite{wang2004image}, which compares the mean, the variance and the covariance of the fields.
This enables a comprehensive evaluation of whether the physical structures are reproduced rather than whether they are at the exact positions.

Following our analysis in the two-dimensional extreme gust encounter, the linear interpolation is compared to the models without and with the evolution.
Since the linear interpolation does not resolve the flow between the sensors, their spatial derivative are greatly affected, resulting in non-physical, voxelized reconstruction in the field of $\omega_z$ and $Q$.
The model without evolution keeps the core of the vortex gust in front of the leading edge, outside the dashed box in figure~\ref{fig11}, which marks the vortex gust in the reference.
The present evolved model accurately reproduces the velocity fields, including the paired flow structures with opposite signs above the aerofoil.

The spanwise velocity $w$ reports a larger error than $u$ and $v$, since the free stream is along $x$ and the vortex gust induces velocity mainly in the $(x, y)$ plane~\cite{yamamoto2026lift}.
In $\omega_z$ and $Q$, the evolved model reproduces the core of the vortex gust, the vortex tube of the gust spanning the domain and the rib structures in the wake, while the thin structures near the leading edge appear as rods aligned with the span.
The SSIM of $\omega_z$ and $Q$ of the evolved model are higher than those of the interpolation and of the model without evolution, indicating that the evolved model reproduces the vortical structures well even for the three-dimensional interaction case.

With the current three-dimensional flow, we further study the robustness of the current model against noisy sensor inputs.
While the noise analysis is important from the practical aspect, we are also interested in how much the current evolutional bases, which are the key to accurate extrapolatory reconstruction for transient flows, can be accurately identified under noisy sensor assimilations.
We consider adding Gaussian noise to each velocity component read by the sensors,
\begin{equation}
  \tilde{\bm{s}}_n = \bm{s}_n + \sigma_n \bm{\delta}_n,
  \label{eq:noise}
\end{equation}
where $\bm{\delta}_n$ is sampled independently from $\mathcal{N}(\bm{0}, \bm{I})$ at each time step, and $\sigma_n$ sets the noise level relative to the free-stream velocity.
The noisy readings $\tilde{\bm{s}}_n$ replace $\bm{s}_n$ both in the model input and in the residual.

The error of the velocity increases with the noise level, as shown in figure~\ref{fig12}.
For $\sigma_n = 0.1$, the core of the vortex gust and the paired vortex tubes are still reproduced. 
The velocity for $\sigma_n = 0.2$ retains the large-scale distribution around the vortex gust, whereas the isosurfaces of $Q$ break into fragments spread over the domain, likely because $Q$ is computed from the velocity gradient, which amplifies the noise at small scales.
Focusing on the error over the evolution, the increase appears at the first step for every noise level and does not grow until the end.
The noise thus enters each update through the readings, but does not accumulate as the model is evolved.

\section{Concluding remarks}\label{sec:conclusion}

This study considered evolutional machine-learning-based flow field reconstruction, which updates the weight distribution of a trained model with sensor readings, enabling the reconstruction of flow structures absent from the training window.
With an example of a two-dimensional extreme vortex-gust–aerofoil interaction, we showed that the evolved model reconstructs the transient flow after the gust encounter, even when the training window ends before the gust reaches the aerofoil.
In this reconstruction, moving the sensors over time compensated for their number, and a smoothness penalty that preserves edges of the vortices reduced errors in quiescent regions.
We also performed the evolution for the flow in a three-dimensional domain, showing that the evolved model follows the vortical structures that vary along the span without accumulating the noise in the readings.
These results imply that the weight distribution updated with the sensor readings can be regarded as time-varying bases that can account for the flow after the training window~\cite{zamani2026data}.

The present findings suggest that transient flows can be described by lower-dimensional variables and time-varying modes, even when the flows do not appear in the training window.
Time-varying modes have been derived from the linearised governing equations or flow field data and used to represent transient flows \cite{babaee2016minimization,zamani2026data}.
Building upon the previous studies, the present approach updates the bases of a nonlinear reconstruction model with the sensor readings alone.
By examining how the bases change over time, we could further seek how the structures that emerge after the training window are represented by lower-dimensional variables.

As the update of the model does not require spatially high-resolution flow fields, one can consider applying the present approach to experimental measurements in which only sensor readings are available.
The approach could also be applied to problems whose governing equations are unknown.
The current technique with the concept of evolutional bases can support data-driven studies for fluid flows with an unsteady, aperiodic base state.

\section*{Acknowledgements}

K.F. acknowledges support from the JSPS KAKENHI grant nos. JP25K23418 and JP26K01129, the JST PRESTO grant no. JPMJPR25KA, and the MEXT Coordination Funds for Promoting Aerospace Utilization grant no. JPJ000959.
Part of this work was carried out using computational resources of the supercomputer Grand Chariot 2 provided by Hokkaido University through the HPCI System Research Projects (Project ID: hp260005).

\section*{Declaration of interests}

The authors report no conflict of interest.

\bibliographystyle{unsrt}  
\bibliography{refs}

\end{document}